\documentclass[superscriptaddress,onecolumn,english,floatfix,aps,prd,amsmath,amssymb,longbibliography]{revtex4-2}
\usepackage{epsfig}
\usepackage[latin1]{inputenc}
\usepackage{multirow}
\usepackage{comment}
\usepackage{color}
\usepackage{array}
\usepackage{enumitem}
\usepackage{amsmath}
\usepackage{times}
\usepackage[table,xcdraw]{xcolor}
\usepackage{xcolor}
\usepackage{epsfig}
\usepackage{bm}
\usepackage{subfigure}
\usepackage{amsmath}
\usepackage{amssymb}
\usepackage{graphicx}
\usepackage[colorlinks=true]{hyperref}
\hypersetup{citecolor=blue,linkcolor=blue,urlcolor=blue}

\begin{document}

%
\title{A general discussion on the relation between divergences in the dynamical Casimir effect and the discontinuities in the velocity and acceleration of the mirror}

\author{Odemar Julião do N. Neto}
\email{odemar.neto@icen.ufpa.br}
\affiliation{Faculdade de F\'{i}sica, Universidade Federal do Par\'{a}, 66075-110, Bel\'{e}m, Brazil}

\author{Maxwell F. de Araújo}
\email{maxwell.araujo@icen.ufpa.br}
\affiliation{Faculdade de F\'{i}sica, Universidade Federal do Par\'{a}, 66075-110, Bel\'{e}m, Brazil}

\author{Stanley S. Coelho}
\email{stanley.coelho@icen.ufpa.br}
\affiliation{Faculdade de F\'{i}sica, Universidade Federal do Par\'{a}, 66075-110, Bel\'{e}m, Brazil}
\affiliation{Instituto Federal de Educa\c{c}\~{a}o, Ci\^{e}ncia e Tecnologia do Piau\'{i}, Campus S\~{a}o Raimundo Nonato, 64770-000, S\~{a}o Raimundo Nonato, Brazil}

\author{Danilo T. Alves}
\email{danilo@ufpa.br}
\affiliation{Faculdade de F\'{i}sica, Universidade Federal do Par\'{a}, 66075-110, Bel\'{e}m, Brazil}

\date{\today}
\begin{abstract}
Considering a real massless scalar field in a two-dimensional spacetime, Moore [J. Math. Phys., 11, 1970] predicted in 1969 the creation of particles by the excitation of the quantum vacuum in a cavity with a moving mirror, a phenomenon usually known as the dynamical Casimir effect.
Using perturbative calculations, Moore showed that, for non-relativistic mirror motion, the number of particles created (and hence the total energy in the cavity) diverges if the velocity of the moving mirror exhibits a discontinuity.
In this way, Moore showed that even by considering that the field in the cavity initially has a finite energy equal to the static Casimir energy, its subsequent energy can diverge once one of the mirrors begins to move.
Since then, several articles have investigated the relation between divergences in the energy density or total energy inside a cavity after a mirror begins to move and discontinuities in its velocity or acceleration. These studies have all been limited to non-relativistic motion, as in Moore's analysis, or to specific laws of motion.
In the present work, using exact calculations, we make a general discussion on the relation between divergences in the total energy and in the energy density and the discontinuities in the velocity and acceleration for a one-dimensional dynamical cavity.
Considering a general law of motion (even relativistic), we show in an exact manner that divergences appear in the total energy if there is a discontinuity in the mirror velocity, whereas if the velocity is continuous but the acceleration is discontinuous
we have a propagating Dirac $\delta$ pulse in the energy density. 
In this way, our results generalize the corresponding discussions found in the literature.
\end{abstract}

\maketitle


\section{Introduction}

The interaction between quantum fields and moving mirrors resulting in the creation of real particles from vacuum was first investigated by Moore \cite{Moore-JMP-1970}, and other pioneering authors in the 1970s 
\cite{DeWitt-PhysRep-1975,Fulling-Davies-PRSA-1976,Davies-Fulling-PRSA-1977,Davies-Fulling-PRSA-1977-II,Candelas-JMP-1976,Candelas-PRSA-1977}. 
Since then, hundreds of articles have been devoted to this phenomenon, known as the dynamical Casimir effect (DCE) (see Refs. \cite{Dalvit-CasimirPhysics-2011,Dodonov-Phys-2020} and those therein), 
with experiments detecting photons created via excitation of the quantum vacuum
already done \cite{Wilson-Nature-2011,Lahteenmaki-2013, Vezzoli-2019, Schneider-et-al-PRL-2020}.
Moore investigated the quantum field inside a one-dimensional cavity formed by a static mirror located at $x=0$, and a moving mirror with a prescribed law for the movement given by $x=L(t)$, with the field satisfying the Dirichlet boundary condition at the mirrors 
[$\hat{\phi}(t,0)=0$ and $\hat{\phi}\!\left(t,L(t)\right)=0$]. 
Since this model was considered by Moore \cite{Moore-JMP-1970},
one-dimensional models have had an important role in the investigation 
of the DCE, having been considered by DeWitt \cite{DeWitt-PhysRep-1975},
Fulling and Davies \cite{Fulling-Davies-PRSA-1976}, and also
in many other works as, for instance, in Refs. \cite{Dodonov-Klimov-PRA-1996,Alves-Farina-MaiaNeto-JPA-2003,Alves-Farina-Granhen-PRA-2006,
Alves-Granhen-PRA-2008, Alves-Granhen-Lima-PRD-2008, Alves-Granhen-Silva-Lima-PLA-2010, Alves-Granhen-Silva-Lima-PRD-2010,Alves-Granhen-CPC-2014,Good-PRD-2016,Good-PRD-2020,Good-Orlando-PRD-2021,Silva-Farina-PRD-2011,Silva-Braga-Rego-Alves-PRD-2015,
Silva-Braga-Alves-PRD-2016,Silva-Braga-Rego-Alves-PRD-2020,Rego-Braga-Silva-Alves-PRD-2022,Law-PRL-1994,Cole-Schieve-PRA-1995,Cole-Schieve-PRA-2001}. A one-dimensional model also served as part of the theoretical basis \cite{Johansson-PRL-2009,Johansson-et-al-PRA-2010,Johansson-et-al-PRL-2013} for the first experimental observation of photon creation from vacuum, reported in Ref. \cite{Wilson-Nature-2011}.

Since the first theoretical investigations on DCE, divergences in the total number of created particles, in
the energy and in the energy density have been discussed, and related with the abrupt motion of the mirror.
In Moore's pioneering paper \cite{Moore-JMP-1970}, there is a discussion on the divergence in the number of created particles in a dynamical cavity.
Assuming the adiabatic (non-relativistic) limit ($\vert L^{\prime}(t)\vert\ll 1$) (we assume $\hbar = c = 1$ throughout this paper), so that Moore's function $R$ is sufficiently smooth, Moore obtained a formula for the total number of created particles, and also that this number is divergent if the law of motion presents a discontinuity in the velocity, whereas this number is finite if the mirror velocity is continuous.
Fulling--Davies \cite{Fulling-Davies-PRSA-1976} and
Castagnino--Ferraro \cite{Castagnino-Ferraro-AnnPhys-1984}, 
investigating laws of motion where the mirror is in uniform motion during a certain interval of time and is static before and after it, show that, except for very specific situations, the number of created particles and the total energy are divergent due to discontinuities in the velocities, i.e., due to infinite accelerations, with pulses of energy emitted when the discontinuities occur (according to Fulling and Davies, for the model investigated the pulse of energy is characterized
by $\delta^\prime$-type singularities, coming from $R^\prime$).
Law \cite{Law-PRL-1994} investigated a law of motion with continuous velocity but discontinuous acceleration.
%
%
The author finds an expression for the energy density that contains a term involving a Dirac $\delta$ function,
which he associated with the abrupt acceleration of the mirror at the beginning of the motion, but which results in a finite total energy.  
A similar comment on the presence of a $\delta$ term in the energy density is done
by Wu et al. \cite{Wu-PRA-1999}, who investigated a family of exact analytical solutions to 
resonant laws of motion which have the one investigated by Law \cite{Law-PRL-1994} 
as a particular case.
%
%
Cole and Schieve \cite{Cole-Schieve-PRA-1995}, using a geometric method to investigate the energy density in a one-dimensional cavity, observed that discontinuities in the velocity or acceleration of the mirror gives rise to terms that depend on $\delta$ functions in the energy density.
%
%
Cole--Schieve \cite{Cole-Schieve-PRA-1995} and Law \cite{Law-PRL-1994} argue that, in the resonant movements investigated by them, the $\delta$ terms will reflect back and forth between the mirrors, without change, so that the $\delta$ term can be ignored for the long-time behavior of the energy density.
Ford and Roman \cite{Ford-Roman-PRD-2004} investigated trajectories where an initially static mirror abruptly begins to accelerate positively (or negatively) to the right (or left) with a constant acceleration, but without
jumps in the velocity. At this time, the mirror emits a $\delta$ function pulse of negative (or positive) energy.
After that, the mirror abruptly stops accelerating, acquiring a non-null velocity, emitting a $\delta$ function pulse of positive (or negative) energy. 

All the papers mentioned above gave fundamental contributions
to the discussion on the divergences in the total number of created particles, 
in the energy and in the energy density, and
their relation with the abrupt motion of the mirror.
However, the discussions have been done in the context of specific
laws of motion \cite{Fulling-Davies-PRSA-1976,Castagnino-Ferraro-AnnPhys-1984,
	Law-PRL-1994,Wu-PRA-1999,Ford-Roman-PRD-2004}, 
non-relativistic laws of motion \cite{Moore-JMP-1970}, or,
even making an analysis based on the general formula for the energy density
\cite{Cole-Schieve-PRA-1995} did not discuss, for example, situations involving
$\delta^\prime$ terms or those leading to divergences in the total energy.

%
In the present work, we consider a general law of motion $L(t)$ and use
the general formulas for the energy density given by Cole and Schieve \cite{Cole-Schieve-PRA-2001}, and make a general discussion on the relation between divergences in the total energy and in the energy density with the discontinuities in $L^\prime(t)$ and $L^{\prime\prime}(t)$ (the prime indicates the derivative with respect to the argument).
We show in an exact manner that divergences appear in the total energy if there is a discontinuity in the mirror velocity, whereas if the velocity is continuous but the acceleration is discontinuous, we have a propagating Dirac $\delta$ pulse in the energy density.
In this way, our results generalize the discussions found in the literature (see, for instance, Refs.~\cite{Moore-JMP-1970,Fulling-Davies-PRSA-1976,Castagnino-Ferraro-AnnPhys-1984,Cole-Schieve-PRA-1995,Law-PRL-1994,Wu-PRA-1999,Ford-Roman-PRD-2004}).

The paper is organized as follows. In Sec. \ref{sec:geometric_method}, we briefly present the method proposed by Cole and Schieve to calculate the energy density inside the cavity, which will serve as the basis for our calculations. In Sec. \ref{sec:model_formulas}, we present our generalized model and the expressions that we use to calculate the energy density. In Sec. \ref{sec:total_energy_results} we calculate the total energy inside the cavity and present our results. In Sec. \ref{sec:final_remarks}, we present our final remarks.


\section{A geometric exact method to obtain the renormalized energy density in a one-dimensional dynamical cavity}\label{sec:geometric_method}

When the field is initially in the vacuum state, the renormalized energy density $\mathcal{T}$ inside the cavity is defined by \cite{Cole-Schieve-PRA-1995, Cole-Schieve-PRA-2001,Alves-Granhen-Silva-Lima-PRD-2010}
\begin{equation}
	\mathcal{T}(t,x) = -f(v) - f(u), \label{eq:ED_GM}
\end{equation}
where $v=t+x$ and $u=t-x$.
The function $f$ obeys a fundamental recursive relation at the moving mirror, given by
\begin{equation}
	f[t+L(t)] = f[t-L(t)]\mathcal{A}(t) + \mathcal{B}(t), \label{eq:recursive}
\end{equation}
where the functions $\mathcal{A}(t)$ and $\mathcal{B}(t)$ are defined in terms of the derivatives of $L(t)$ \cite{Cole-Schieve-PRA-1995, Cole-Schieve-PRA-2001}:
\begin{eqnarray}
	\mathcal{A}(t) &=& \left[\frac{1 - L'(t)}{1 + L'(t)}\right]^2 \label{eq:A_func}, \\
	\mathcal{B}(t) &=& -\frac{1}{12\pi} \frac{L'''(t)}{[1+L'(t)]^3 [1-L'(t)]} - \frac{1}{4\pi} \frac{[L''(t)]^2 L'(t)}{[1+L'(t)]^4 [1-L'(t)]^2} \label{eq:B_func}.
\end{eqnarray}
\begin{figure}[h]
	\centering
	\includegraphics[scale=0.8]{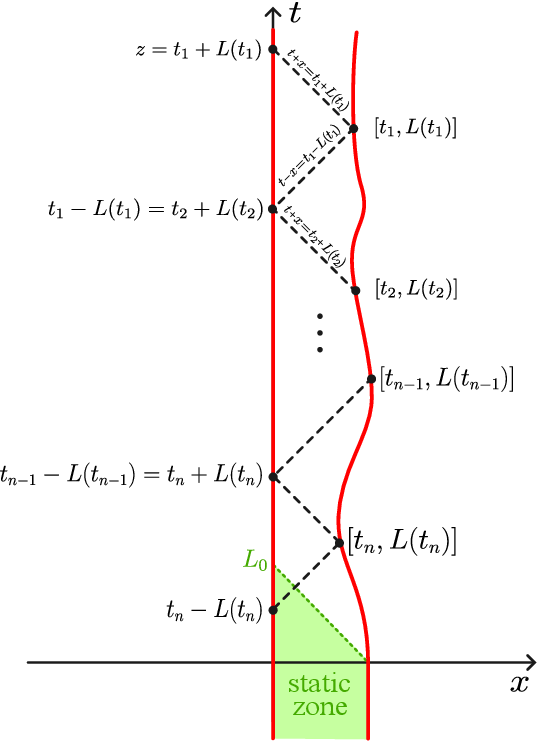}
	\caption{The solid red lines represent the trajectories of the cavity boundaries, where the left mirror remains static at $x=0$, while the right mirror remains at rest for $t \leq 0$ before executing an arbitrary law of motion for $t>0$. This cavity has an initial length $L_0$. The black dashed lines indicate the null lines (which can be $v=t+x$ or $u=t-x$). The green dashed line represents the null line $L_0$, which indicates the beginning of the region called the static zone (highlighted in light green).}
	\label{fig:metodo-geo}
\end{figure}
%
%
The procedure to find $f(z)$, solving recursively Eq.~\eqref{eq:recursive}, starts by setting $z=t_1+L(t_1)$ and tracing the null line $v=t_1+L(t_1)$ backward in time until it meets the moving mirror at $[t_1,L(t_1)]$ (see Fig. \ref{fig:metodo-geo}) \cite{Cole-Schieve-PRA-1995, Cole-Schieve-PRA-2001,Alves-Granhen-CPC-2014,Alves-Granhen-Silva-Lima-PRD-2010}.
From Eq.~\eqref{eq:recursive}, after the first reflection traced back on the moving boundary, we get
the relation $f(z) = f[t_1-L(t_1)]\mathcal{A}(t_1) + \mathcal{B}(t_1)$.
Now, we set $t_1-L(t_1)=t_2+L(t_2)$, and, after the second reflection on the moving boundary, we get $f(z) = f[t_2-L(t_2)]\mathcal{A}(t_2)\mathcal{A}(t_1) + \mathcal{B}(t_2)\mathcal{A}(t_1)+\mathcal{B}(t_1)$.
This process continues until a null line gets into a static
zone, where $f=f^{(s)}$ is known. At the end,
one gets
\begin{equation}
	f(z)=f^{(s)}\tilde{\mathcal{A}}(z)+\tilde{\mathcal{B}}(z), \label{eq:rec_sol} \\
\end{equation}
in which the functions $\tilde{\mathcal{A}}$ and $\tilde{\mathcal{B}}$ are given respectively by
\begin{eqnarray}
	{\cal \tilde{A}}(z)&=&\prod_{i=1}^{n(z)}{\cal A}[t_{i}(z)],\label{eq:A}\\
	{\cal \tilde{B}}(z)&=&\sum_{j=1}^{n(z)}{\cal B}[t_{j}(z)]\prod_{i=1}^{j-1}{\cal A}[t_{i}(z)] \label{eq:B},
\end{eqnarray}
where $n(z)$ is the number of reflections at the moving mirror that we encounter as we trace a sequence of null lines backward from $z$ until we reach the time axis in the static region (see Fig.~\ref{fig:metodo-geo}) \cite{Cole-Schieve-PRA-1995}.
Furthermore, for a given null line $v$, the instants $t_1, t_2, ..., t_i$ are calculated via
\begin{equation}
	v=t_1(v)+L(t_1(v)) \label{eq:t_1_v}
\end{equation}
and $t_{i+1}+L(t_{i+1})=t_i-L(t_i)$ (for more details, see Refs. \cite{Cole-Schieve-PRA-1995, Cole-Schieve-PRA-2001, Alves-Granhen-Silva-Lima-PRD-2010, Alves-Granhen-CPC-2014}).
Since we are considering that the field satisfies the Dirichlet condition on both boundaries, then \cite{Alves-Granhen-Silva-Lima-PRD-2010}
\begin{equation}
	f^{(s)}=\frac{\pi}{48L^2_0},
	\label{eq:f_estatic}
\end{equation}
where $L_0$ is the initial length of the cavity. 
Substituting the solution given by Eq.~\eqref{eq:rec_sol} into Eq.~\eqref{eq:ED_GM}, we obtain the exact formula for the vacuum energy density at any point $(t,x)$ inside the cavity \cite{Alves-Granhen-CPC-2014,Alves-Granhen-Silva-Lima-PRD-2010}:
\begin{equation}
	\mathcal{T}(t,x) = -f^{(s)}[\tilde{\mathcal{A}}(u) + \tilde{\mathcal{A}}(v)] - \tilde{\mathcal{B}}(u) - \tilde{\mathcal{B}}(v). \label{eq:ED_MG}
\end{equation}
%

\section{The model and basic formulas}\label{sec:model_formulas}

\begin{figure}[h]
	\centering
	
	\includegraphics[scale=0.8]{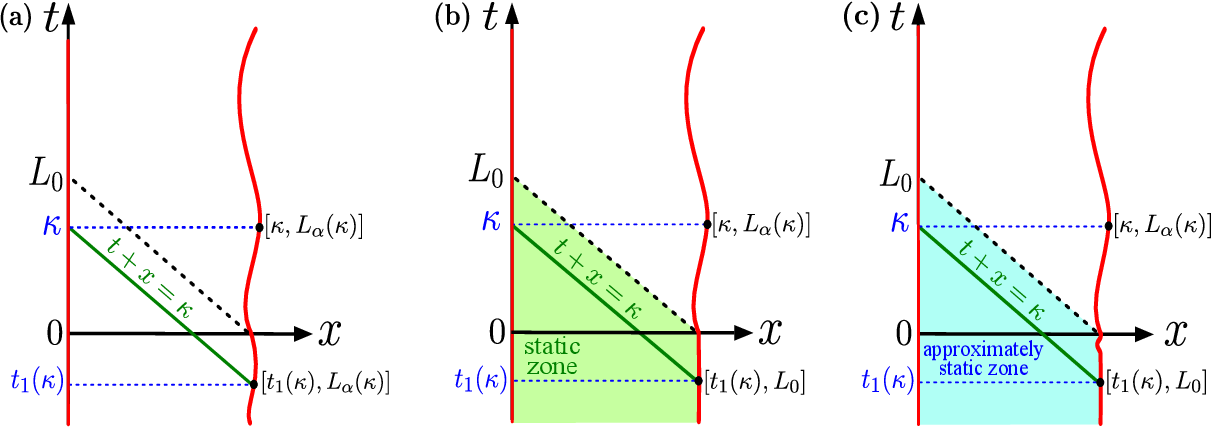}
	\caption{
		(a) A cavity in which the trajectory of the right mirror is given by Eq.~\eqref{eq:Heav_motion} for an arbitrary value of $\alpha$. 
		We highlight the instant $\kappa$ (blue dotted line), in which we concentrate our investigation. 
		We also highlight the null line $t+x=\kappa$ (green solid lines) associated with the instant $t=\kappa$. 
		The null line $t+x=\kappa$ encounters the right mirror at the point $[t_1,L_{\alpha}(t_1)]$.
		(b) A cavity in which the trajectory of the right mirror is given by Eq.~\eqref{eq:Heav_mot_limit} in which $\alpha\to0^{+}$, such that this mirror is static for $t<0$ and the null line $t+x=\kappa$ encounters the right mirror at the point $[t_1,L_{0}]$.
		The light green shading indicates the static zone, where $t+x<L_0$.
		(c) A cavity in which the trajectory of the right mirror is given by Eq.~\eqref{eq:Heav_motion} for a small $\alpha$, such that this mirror is practically static for $t<0$ and the null line $t+x=\kappa$ encounters the right mirror at the point $[t_1,L_{\alpha}(t_1)]\approx[t_1,L_{0}]$.
		The light blue shaded area indicates the approximately static zone, where $t+x<L_0$.}
	\label{fig:cav_mov_heav}
\end{figure}

The model we investigate consists of a one-dimensional cavity in which the left mirror is static at $x = 0$. 
The right mirror has a velocity given by
\begin{equation}
	L'_{\alpha}(t)=\theta_{\alpha}(t)l'(t), \label{eq:Heav_vel}
\end{equation}
where the function $\theta_{\alpha}$ ($\alpha>0$) is a representation of the Heaviside function given by \cite{Haykin-2009}
\begin{equation}
	\theta_{\alpha}(t)=\frac{1}{1+e^{-\frac{t}{\alpha}}}, \label{eq:theta_alpha}
\end{equation}
and $l(t)$ is an infinitely differentiable function $(C^{\infty})$ and satisfies the conditions $l(0)=0$ and $|l'(t)|<1$. 
Since $0<\theta_{\alpha}(t)<1$ for any value of $\alpha$, we have $|l'(t)|<1\Rightarrow|L'_{\alpha}(t)|<1$.
Taking this into account, our calculations apply to relativistic and large-amplitude motion.
%
%
%
We highlight that the presence of $\theta_{\alpha}$ in Eq.~\eqref{eq:Heav_vel} is merely a mathematical tool to help us identify, in general terms, the source of the divergences.
Taking the derivative of Eq.~\eqref{eq:theta_alpha}, one obtains the following representation of the Dirac delta function: 
\begin{eqnarray}
	\frac{d\theta_{\alpha}}{dt}=\frac{e^{-\frac{t}{\alpha}}}{\alpha\left(1+e^{-\frac{t}{\alpha}}\right)^{2}}\equiv\delta_{\alpha}(t).\label{eq:delta_alpha}
\end{eqnarray}
In the limit $\alpha\to0^{+}$, we obtain
\begin{eqnarray}
	\lim_{\alpha\to0^{+}}\theta_{\alpha}(t)&=&\theta(t)=\begin{cases}
		0, & t<0,\\
		1/2, & t=0,\\
		1, & t>0, \label{eq:theta_lim}
	\end{cases}
\end{eqnarray}
and
\begin{eqnarray}
	\lim_{\alpha\to0^{+}}\delta_{\alpha}(t)&=&\delta(t)=\begin{cases}
		\infty, & t=0,\\
		0, & t\neq0. \label{eq:delta_lim}
	\end{cases}
\end{eqnarray}
To find the trajectory of the right mirror, we integrate Eq.~\eqref{eq:Heav_vel} and use the initial condition $L_{\alpha}(0)=L_0$.
In this way, one obtains
\begin{equation}
	L_{\alpha}(t)=L_{0}+\int_{0}^{t}\theta_{\alpha}(s)l'(s)ds. \label{eq:Heav_motion}
\end{equation}
In the limit $\alpha\to0^{+}$, using Eq.~\eqref{eq:theta_lim}, we write Eq.~\eqref{eq:Heav_motion} as
\begin{equation}
	\lim_{\alpha\to0^{+}}L_{\alpha}(t)=\begin{cases}
		L_{0}, & t\leq0,\\
		L_{0}+l(t), & t>0. \label{eq:Heav_mot_limit}
	\end{cases}
\end{equation}
The instant in which we concentrate our investigation is $t=\kappa$, where $0<\kappa<L_0$ (see Fig. \ref{fig:cav_mov_heav}).
It is sufficient to restrict our investigation to this time interval, since if the energy or energy density diverges at the beginning of the mirror's motion, we need not concern ourselves with what happens to the energy at later times.
%



\section{Total energy in the cavity and the role of discontinuities in the mirror motion}\label{sec:total_energy_results}

For an arbitrary value of $\alpha$, the null line $t+x=\kappa$ meets the right mirror at $[t_1,L_{\alpha}(t_1)]$, with the mirror already in motion even for $t<0$ [see Fig.~\ref{fig:cav_mov_heav}(a)].
On the other hand, according to Eqs.~\eqref{eq:recursive} and \eqref{eq:Heav_motion}, we have [see Fig.~\ref{fig:cav_mov_heav}(b)]:
\begin{eqnarray}
	\ensuremath{\lim_{\alpha\to0^{+}}[t_{1},L_{\alpha}(t_{1})]}&=&[t_{1},L_{0}],\\
	\ensuremath{\lim_{\alpha\to0^{+}}f(u)|_{u<L_{0}}}&=&f^{(s)}, \label{eq:equal-f_u_est} \\
	\lim_{\alpha\to0^{+}}f(v)|_{L_{0}<v<\kappa+L_{\alpha}(\kappa)}&=&f^{(s)}\mathcal{A}(t_1(\kappa+x))
	+\mathcal{B}(t_1(\kappa+x)). \label{eq:equal-f_v_est}
\end{eqnarray}
%
%
Eq.~\eqref{eq:equal-f_u_est} indicates that, in the limit $\alpha\to0^{+}$, the mirror is static for $t<0$, and the contribution $f(u)$ to the energy density is the static one.
However, instead of taking this limit, we initially consider $\alpha$ sufficiently small, so that [see Fig.~\ref{fig:cav_mov_heav}(c)]:
\begin{eqnarray}
	[t_{1},L_{\alpha}(t_{1})]&\approx&[t_{1},L_{0}],\\
	f(u)|_{u<L_{0}}&\approx&f^{(s)}, \label{eq:f_u_est} \\
	f(v)|_{L_{0}<v<\kappa+L_{\alpha}(\kappa)}&\approx&f^{(s)}\mathcal{A}(t_1(\kappa+x))
	+\mathcal{B}(t_1(\kappa+x)), \label{eq:f_v_est}
\end{eqnarray}
letting the limit $\alpha\to0^{+}$ to be taken only at the end of our calculations. 
This enables us to manipulate the representations of the Dirac delta and Heaviside functions in such a manner that the divergent terms in the total energy and energy density become explicit.
%
%

%
Substituting Eqs.~\eqref{eq:f_u_est} and \eqref{eq:f_v_est} into Eq.~\eqref{eq:ED_GM}, we find
\begin{equation}
	{\cal T}(\kappa,x)\approx-f^{(s)}\left[1+{\cal A}(t_1(\kappa+x))\right]-{\cal B}(t_1(\kappa+x)), \label{eq:T_approx_kappa}
\end{equation}
where $t_1(\kappa+x)$ is the instant at which the null line $\kappa+x$ encounters the right mirror (see Fig. \ref{fig:cav_mov_heav}). 
The instant $t_1$ is obtained via Eq.~\eqref{eq:t_1_v}.
To calculate the total energy inside the cavity at time $\kappa$, we integrate Eq.~\eqref{eq:T_approx_kappa} from 0 to $L_{\alpha}(\kappa)$ and obtain
\begin{equation}
	\int_{0}^{L_{\alpha}(\kappa)}{\cal T}(\kappa,x)dx\approx-f^{(s)}\left[L_{\alpha}(\kappa)+\int_{0}^{L_{\alpha}(\kappa)}{\cal A}(t_1(\kappa+x))dx\right]-\int_{0}^{L_{\alpha}(\kappa)}{\cal B}(t_1(\kappa+x))dx. \label{eq:TE_kappa}
\end{equation}
For later calculations, it is important to obtain $t_1(\kappa)$. 
Taking this into account, let us consider that the null line 
\begin{eqnarray}
	\kappa=t_1(\kappa)+L_{\alpha}(t_1(\kappa)), \label{eq:kappa_nl}
\end{eqnarray}
meets the right mirror at an instant $t_1<0$, as shown in Fig. \ref{fig:cav_mov_heav}. Substituting Eq.~\eqref{eq:Heav_motion} into Eq. $\eqref{eq:kappa_nl}$, we have 
\begin{equation}
	\kappa=t_{1}(\kappa)+L_{0}+\int_{0}^{t_{1}(\kappa)}\theta_{\alpha}(s)l'(s)ds. \label{eq:t_1_kappa}
\end{equation}
%


To calculate the total energy inside the cavity at time $\kappa$, we use Eq.~\eqref{eq:TE_kappa}. Therefore, we must calculate $\int_{0}^{L_{\alpha}(\kappa)}{\cal A}(t_{1}(\kappa+x))dx$ and $\int_{0}^{L_{\alpha}(\kappa)}{\cal B}(t_{1}(\kappa+x))dx$.


\subsection{Calculating $\int_{0}^{L_{\alpha}(\kappa)}{\cal A}(t_{1}(\kappa+x))dx$}

Using Eq.~\eqref{eq:A_func}, we write
\begin{equation}
	\int_{0}^{L_{\alpha}(\kappa)}{\cal A}(t_{1}(\kappa+x))dx=\int_{0}^{L_{\alpha}(\kappa)}\left[\frac{1-L'_{\alpha}(t_{1}(\kappa+x))}{1+L'_{\alpha}(t_{1}(\kappa+x))}\right]^{2}dx.
\end{equation}
By means of Eq.~\eqref{eq:Heav_vel}, this term is rewritten as 
\begin{equation}
\int_{0}^{L_{\alpha}(\kappa)}{\cal A}(t_{1}(\kappa+x))dx=\int_{0}^{L_{\alpha}(\kappa)}\left[\frac{1-\theta_{\alpha}(t_{1}(\kappa+x))l'(t_{1}(\kappa+x))}{1+\theta_{\alpha}(t_{1}(\kappa+x))l'(t_{1}(\kappa+x))}\right]^{2}dx.
\end{equation}
Considering the following variable substitution:
\begin{equation}
	\mu=\frac{t_{1}(\kappa+x)} {\alpha}, \label{eq:subs_var_mu}
\end{equation}
we write
\begin{equation}
\int_{0}^{L_{\alpha}(\kappa)}{\cal A}(t_{1}(\kappa+x))dx=\int_{\frac{t_{1}(\kappa)}{\alpha}}^{\frac{\kappa}{\alpha}}\left[\frac{1-\theta_{\alpha}(\mu\alpha)l'(\mu\alpha)}{1+\theta_{\alpha}(\mu\alpha)l'(\mu\alpha)}\right]^{2}\frac{\alpha}{t'_{1}(\kappa+x)}d\mu,
\end{equation}
where
\begin{equation}
\theta_{\alpha}(\mu\alpha)=G(\mu)=\frac{1}{1+e^{-\mu}}. \label{eq:G(u)}
\end{equation}
To calculate $t'_1(v)$, we use Eqs.~\eqref{eq:t_1_v} and \eqref{eq:Heav_vel} to find
\begin{equation}
	t'_{1}(\kappa+x)=\frac{1}{1+L'_{\alpha}(t_{1}(\kappa+x))}=\frac{1}{1+\theta_{\alpha}(t_{1}(\kappa+x))l'(t_{1}(\kappa+x))}. \label{eq:t_1_prime}
\end{equation}  
Therefore, we obtain
\begin{equation}
\int_{0}^{L_{\alpha}(\kappa)}{\cal A}(t_{1}(\kappa+x))dx=\int_{\frac{t_{1}(\kappa)}{\alpha}}^{\frac{\kappa}{\alpha}}\alpha\frac{\left[1-G(\mu)l'(\mu\alpha)\right]^{2}}{\left[1+G(\mu)l'(\mu\alpha)\right]}d\mu. \label{eq:num_quad}
\end{equation}
Using the following variable change, $t=\mu\alpha$, in Eq.~\eqref{eq:num_quad}, we find
\begin{equation}
	\int_{0}^{L_{\alpha}(\kappa)}{\cal A}(t_{1}(\kappa+x))dx=\int_{t_{1}(\kappa)}^{0}\frac{\left[1-G(t/\alpha)l'(t)\right]^{2}}{\left[1+G(t/\alpha)l'(t)\right]}dt+\int_{0}^{\kappa}\frac{\left[1-G(t/\alpha)l'(t)\right]^{2}}{\left[1+G(t/\alpha)l'(t)\right]}dt. \label{eq:qualquer}
\end{equation}
Now we take the limit $\alpha\to0^{+}$ in Eq.~\eqref{eq:qualquer}.
In this limit, according to Eq.~\eqref{eq:t_1_kappa}, we have $t_{1}(\kappa)=\kappa-L_{0}<0$.
In addition, according to Eq.~\eqref{eq:G(u)}, $G(t/\alpha)\to0$ if $t<0$ and $G(t/\alpha)\to1$ if $t>0$.
In this way, we obtain
\begin{equation}
	\lim_{\alpha\to0^{+}}\int_{0}^{L_{\alpha}(\kappa)}{\cal A}(t_{1}(\kappa+x))dx	=L_{0}-\kappa+\int_{0}^{\kappa}\frac{\left[1-l'(t)\right]^{2}}{\left[1+l'(t)\right]}dt. \label{eq:result_A}
\end{equation}


\subsection{Calculating $\int_{0}^{L_{\alpha}(\kappa)}{\cal B}(t_{1}(\kappa+x))dx$}

Using Eq.~\eqref{eq:B_func}, for simplicity, we define
\begin{equation}
	{\cal B}(t)={\cal B}_{\text{I}}(t)+{\cal B}_{\text{II}}(t),
\end{equation}
where
\begin{eqnarray}
	{\cal B}_{\text{I}}(t)&=&-\frac{1}{12\pi}\frac{L^{\prime\prime\prime}\left(t\right)}{\left[1+L^{\prime}\left(t\right)\right]^{3}\left[1-L^{\prime}\left(t\right)\right]}, \label{eq:B_I}\\
	{\cal B}_{\text{II}}(t)&=&-\frac{1}{4\pi}\frac{[L''(t)]^2 L^{\prime}\left(t\right)}{\left[1+L^{\prime}\left(t\right)\right]^{4}\left[1-L^{\prime}\left(t\right)\right]^{2}}. \label{eq:B_II}
\end{eqnarray}
In this way, the integration to analyze the contribution to the energy related to the term ${\cal B}$ at time $\kappa$  is written as
\begin{equation}
	\int_{0}^{L_{\alpha}(\kappa)} {\cal B}(t_{1}(\kappa+x))dx=\int_{0}^ {L_{\alpha}(\kappa)} {\cal B}_{\text{I}}(t_{1}(\kappa+x))dx+\int_{0}^{L_{\alpha}(\kappa)} {\cal B}_{\text{II}}(t_{1}(\kappa+x))dx. \label{eq:B-i-B-ii}
\end{equation}
Let us start by working with the first term on the right-hand side of Eq.~\eqref{eq:B-i-B-ii}.
Using Eqs.~\eqref{eq:B_I} and \eqref{eq:Heav_vel} in this first term, we obtain
\begin{equation}
\int_{0}^{L_{\alpha}(\kappa)}{\cal {\cal B}_{\text{I}}}(t_{1}(\kappa+x))dx=-\frac{1}{12\pi}\int_{0}^{L_{\alpha}(\kappa)}\frac{\delta'_{\alpha}(t_{1})l'(t_{1})+2\delta_{\alpha}(t_{1})l''(t_{1})+\theta_{\alpha}(t_{1})l'''(t_{1})}{\left[1+\theta_{\alpha}(t_{1})l'(t_{1})\right]^{3}\left[1-\theta_{\alpha}(t_{1})l'(t_{1})\right]}dx, \label{eq:B_i_simplificado}
\end{equation}
where, for simplicity, we write $t_1$ for $t_1(\kappa+x)$.
Substituting Eqs.~\eqref{eq:subs_var_mu} and \eqref{eq:t_1_prime} in \eqref{eq:B_i_simplificado}, one obtains
\begin{equation}
\int_{0}^{L_{\alpha}(\kappa)}{\cal {\cal B}_{\text{I}}}(t_{1}(\kappa+x))dx=-\frac{1}{12\pi}\int_{\frac{t_{1}(\kappa)}{\alpha}}^{\frac{\kappa}{\alpha}}\alpha\frac{\delta'_{\alpha}(\mu\alpha)l'(\mu\alpha)+2\delta_{\alpha}(\mu\alpha)l''(\mu\alpha)+\theta_{\alpha}(\mu\alpha)l'''(\mu\alpha)}{\left[1+\theta_{\alpha}(\mu\alpha)l'(\mu\alpha)\right]^{2}\left[1-\theta_{\alpha}(\mu\alpha)l'(\mu\alpha)\right]}d\mu, \label{eq:int-B-i}
\end{equation}
where
\begin{equation}
	\delta_{\alpha}(\mu\alpha) = \frac{g(\mu)}{\alpha},
	\qquad
	g(\mu) = \frac{e^{-\mu}}{\bigl(1 + e^{-\mu}\bigr)^2}.
	\label{eq:g(u)}
\end{equation}
Defining
\begin{equation}
N(\alpha,\mu)=\frac{1}{\left[1+\theta_{\alpha}(\mu\alpha)l'(\mu\alpha)\right]^{2}\left[1-\theta_{\alpha}(\mu\alpha)l'(\mu\alpha)\right]}=\frac{1}{\left[1+G(\mu)l'(\mu\alpha)\right]^{2}\left[1-G(\mu)l'(\mu\alpha)\right]},
\end{equation}
Eq.~\eqref{eq:int-B-i} now takes the following form:
\begin{eqnarray}
\int_{0}^{L_{\alpha}(\kappa)}{\cal {\cal B}_{\text{I}}}(t_{1}(\kappa+x))dx&=&-\frac{1}{12\pi}\int_{\frac{t_{1}(\kappa)}{\alpha}}^{\frac{\kappa}{\alpha}}\alpha N(\alpha,\mu)l'(\mu\alpha)\delta'_{\alpha}(\mu\alpha)d\mu \nonumber\\
&&-\frac{1}{6\pi}\int_{\frac{t_{1}(\kappa)}{\alpha}}^{\frac{\kappa}{\alpha}}\alpha N(\alpha,\mu)l''(\mu\alpha)\delta_{\alpha}(\mu\alpha)d\mu\nonumber\\
&&-\frac{1}{12\pi}\int_{\frac{t_{1}(\kappa)}{\alpha}}^{\frac{\kappa}{\alpha}}\alpha N(\alpha,\mu)\theta_{\alpha}(\mu\alpha)l'''(\mu\alpha)d\mu.\label{eq:qualquer-2}
\end{eqnarray}
Expressing the last term on the right-hand side of Eq.~\eqref{eq:qualquer-2} in terms of $G$ [see Eq.~\eqref{eq:G(u)}] and using the change of variables given by $t=\mu\alpha$, we obtain
\begin{eqnarray}
\int_{0}^{L_{\alpha}(\kappa)}{\cal {\cal B}_{\text{I}}}(t_{1}(\kappa+x))dx&=&-\frac{1}{12\pi}\int_{\frac{t_{1}(\kappa)}{\alpha}}^{\frac{\kappa}{\alpha}}\alpha N(\alpha,\mu)l'(\mu\alpha)\delta'_{\alpha}(\mu\alpha)d\mu\nonumber\\
&&-\frac{1}{6\pi}\int_{\frac{t_{1}(\kappa)}{\alpha}}^{\frac{\kappa}{\alpha}}\alpha N(\alpha,\mu)l''(\mu\alpha)\delta_{\alpha}(\mu\alpha)d\mu\nonumber\\
&&-\frac{1}{12\pi}\int_{t_{1}(\kappa)}^{\kappa}\frac{G(t/\alpha)l'''(t)}{\left[1+G(t/\alpha)l'(t)\right]^{2}\left[1-G(t/\alpha)l'(t)\right]}dt. \label{eq:int_B_I}
\end{eqnarray}
Now we take the limit $\alpha\to0^{+}$ in Eq.~\eqref{eq:int_B_I}.
In this limit, we again have $t_{1}(\kappa)=\kappa-L_{0}<0$.
Recalling that, as $\alpha\to0^{+}$, $G(t/\alpha)\to0$ for $t<0$ and $G(t/\alpha)\to1$ for $t>0$, and using the results of Appendices~\ref{App_delta} and~\ref{App_delta_linha}, we find
\begin{equation}
	\begin{aligned}
		\lim_{\alpha\to0^{+}}
		\int_{0}^{L_{\alpha}(\kappa)}
		\mathcal{B}_{\mathrm{I}}\bigl(t_1(\kappa+x)\bigr)\,dx
		&= -\frac{1}{12\pi}
		\lim_{\alpha\to0^{+}}
		\left[
		\frac{l'(0)}{\alpha}
		\int_{-a/\alpha}^{a/\alpha}
		\frac{g'(\mu)\,d\mu}
		{\bigl[1+G(\mu)l'(0)\bigr]^2
			\bigl[1-G(\mu)l'(0)\bigr]}
		\right]
		\\[4pt]
		&\quad -\frac{l''(0)}{12\pi}
		\int_{-\infty}^{+\infty}
		\frac{\mu\bigl[1-G(\mu)l'(0)
			+2\bigl(G(\mu)l'(0)\bigr)^2\bigr]}
		{\bigl[1+G(\mu)l'(0)\bigr]^3
			\bigl[1-G(\mu)l'(0)\bigr]^2}
		\,g'(\mu)\,d\mu
		\\[4pt]
		&\quad -\frac{l''(0)}{6\pi}
		\int_{-\infty}^{+\infty}
		\frac{g(\mu)\,d\mu}
		{\bigl[1+G(\mu)l'(0)\bigr]^2
			\bigl[1-G(\mu)l'(0)\bigr]}
		\\[4pt]
		&\quad -\frac{1}{12\pi}
		\int_{0}^{\kappa}
		\frac{l'''(t)\,dt}
		{\bigl[1+l'(t)\bigr]^2\bigl[1-l'(t)\bigr]} . \label{eq:result_B_I}
	\end{aligned}
\end{equation}

As for the second term on the right-hand side of Eq.~\eqref{eq:B-i-B-ii}, by substituting Eq.~\eqref{eq:B_II} into this term, performing the change of variables described by Eq.~\eqref{eq:subs_var_mu}, and using Eq.~\eqref{eq:Heav_vel}, we find
\begin{equation}
	\begin{aligned}
		\int_{0}^{L_{\alpha}(\kappa)}
		\mathcal{B}_{\mathrm{II}}\bigl(t_{1}(\kappa+x)\bigr)\,dx
		&= -\frac{1}{4\pi}
		\int_{\frac{t_{1}(\kappa)}{\alpha}}^{\frac{\kappa}{\alpha}}
		\alpha\frac{
			\delta_{\alpha}^{2}(\mu\alpha)\theta_{\alpha}(\mu\alpha)[l'(\mu\alpha)]^{3}
			+2\delta_{\alpha}(\mu\alpha)[l'(\mu\alpha)]^{2}\theta_{\alpha}^{2}(\mu\alpha)l''(\mu\alpha)
		}{
			\left[1+\theta_{\alpha}(\mu\alpha)l'(\mu\alpha)\right]^{3}
			\left[1-\theta_{\alpha}(\mu\alpha)l'(\mu\alpha)\right]^{2}
		}\,d\mu
		\\
		&\quad -\frac{1}{4\pi}
		\int_{\frac{t_{1}(\kappa)}{\alpha}}^{\frac{\kappa}{\alpha}}
		\alpha\frac{
			\theta_{\alpha}^{3}(\mu\alpha)l'(\mu\alpha)[l''(\mu\alpha)]^{2}
		}{
			\left[1+\theta_{\alpha}(\mu\alpha)l'(\mu\alpha)\right]^{3}
			\left[1-\theta_{\alpha}(\mu\alpha)l'(\mu\alpha)\right]^{2}
		}\,d\mu . \label{eq:int-B-ii}
	\end{aligned}
\end{equation}
Defining
\begin{equation}
M(\alpha,\mu)=\frac{1}{\left[1+\theta_{\alpha}(\mu\alpha)l'(\mu\alpha)\right]^{3}\left[1-\theta_{\alpha}(\mu\alpha)l'(\mu\alpha)\right]^{2}}=\frac{1}{\left[1+G(\mu)l'(\mu\alpha)\right]^{3}\left[1-G(\mu)l'(\mu\alpha)\right]^{2}},
\end{equation}
Eq.~\eqref{eq:int-B-ii} can be written as
\begin{eqnarray}
\int_{0}^{L_{\alpha}(\kappa)}{\cal {\cal B}_{\text{II}}}(t_{1}(\kappa+x))dx&=&-\frac{1}{4\pi}\int_{\frac{t_{1}(\kappa)}{\alpha}}^{\frac{\kappa}{\alpha}}\alpha M(\alpha,\mu)[l'(\mu\alpha)]^{3}\theta_{\alpha}(\mu\alpha)\delta_{\alpha}^{2}(\mu\alpha)d\mu \nonumber\\
&&-\frac{1}{2\pi}\int_{\frac{t_{1}(\kappa)}{\alpha}}^{\frac{\kappa}{\alpha}}\alpha M(\alpha,\mu)[l'(\mu\alpha)]^{2}\theta_{\alpha}^{2}(\mu\alpha)l''(\mu\alpha)\delta_{\alpha}(\mu\alpha)d\mu\nonumber\\
&&-\frac{1}{4\pi}\int_{\frac{t_{1}(\kappa)}{\alpha}}^{\frac{\kappa}{\alpha}}\alpha M(\alpha,\mu)\theta_{\alpha}^{3}(\mu\alpha)l'(\mu\alpha)[l''(\mu\alpha)]^{2}d\mu. \label{eq:qualquer-3}
\end{eqnarray}
Using the function $G$ [Eq.~\eqref{eq:G(u)}] again and the change of variables $t=\mu\alpha$ in the last term on the right-hand side of Eq.~\eqref{eq:qualquer-3}, we obtain
\begin{eqnarray}
	\int_{0}^{L_{\alpha}(\kappa)}{\cal {\cal B}_{\text{II}}}(t_{1}(\kappa+x))dx&=&-\frac{1}{4\pi}\int_{\frac{t_{1}(\kappa)}{\alpha}}^{\frac{\kappa}{\alpha}}\alpha M(\alpha,\mu)[l'(\mu\alpha)]^{3}\theta_{\alpha}(\mu\alpha)\delta_{\alpha}^{2}(\mu\alpha)d\mu \nonumber\\
	&&-\frac{1}{2\pi}\int_{\frac{t_{1}(\kappa)}{\alpha}}^{\frac{\kappa}{\alpha}}\alpha M(\alpha,\mu)[l'(\mu\alpha)]^{2}\theta_{\alpha}^{2}(\mu\alpha)l''(\mu\alpha)\delta_{\alpha}(\mu\alpha)d\mu\nonumber\\
	&&-\frac{1}{4\pi}\int_{t_{1}(\kappa)}^{\kappa}\frac{G^{3}(t/\alpha)l'(t)[l''(t)]^{2}}{\left[1+G(t/\alpha)l'(t)\right]^{3}\left[1-G(t/\alpha)l'(t)\right]^{2}}dt. \label{eq:int_B_II}
\end{eqnarray}
Finally, following the same procedure used to derive Eq.~\eqref{eq:result_B_I}, we take the limit as $\alpha\to0^{+}$ and find (see Appendices~\ref{App_delta} and~\ref{App_delta_quad})
\begin{equation}
	\begin{aligned}
		\lim_{\alpha\to0^{+}}
		\int_{0}^{L_{\alpha}(\kappa)}
		\mathcal{B}_{\mathrm{II}}\bigl(t_1(\kappa+x)\bigr)\,dx
		&= -\frac{1}{4\pi}
		\lim_{\alpha\to0^{+}}
		\left[
		\frac{[l'(0)]^{3}}{\alpha}
		\int_{-\frac{a}{\alpha}}^{\frac{a}{\alpha}}
		\frac{G(\mu)[g(\mu)]^{2}\,d\mu}
		{\bigl[1+G(\mu)l'(0)\bigr]^{3}
			\bigl[1-G(\mu)l'(0)\bigr]^{2}}
		\right]
		\\[4pt]
		&\quad -\frac{[l'(0)]^{2}l''(0)}{4\pi}
		\int_{-\infty}^{+\infty}
		\frac{\mu G(\mu)\bigl[3-G(\mu)l'(0)+2\bigl(G(\mu)l'(0)\bigr)^{2}\bigr]}
		{\bigl[1+G(\mu)l'(0)\bigr]^{4}
			\bigl[1-G(\mu)l'(0)\bigr]^{3}}
		[g(\mu)]^{2}\,d\mu
		\\[4pt]
		&\quad -\frac{[l'(0)]^{2}l''(0)}{2\pi}
		\int_{-\infty}^{+\infty}
		\frac{G^{2}(\mu)g(\mu)\,d\mu}
		{\bigl[1+G(\mu)l'(0)\bigr]^{3}
			\bigl[1-G(\mu)l'(0)\bigr]^{2}}
		\\[4pt]
		&\quad -\frac{1}{4\pi}
		\int_{0}^{\kappa}
		\frac{l'(t)[l''(t)]^{2}\,dt}
		{\bigl[1+l'(t)\bigr]^{3}\bigl[1-l'(t)\bigr]^{2}} . \label{eq:result_B_II}
	\end{aligned}
\end{equation}
%


\subsection{General expression and effects of velocity and acceleration discontinuities}

Considering the limit $\alpha\to0^{+}$ in Eq.~\eqref{eq:TE_kappa} and using Eqs.~\eqref{eq:result_A}, \eqref{eq:result_B_I} and \eqref{eq:result_B_II}, we obtain
\begin{equation}
	\begin{aligned}
		&\lim_{\alpha\to0^{+}}
		\int_{0}^{L_{\alpha}(\kappa)}\mathcal{T}(\kappa,x)\,dx
		= -\frac{\pi}{48L_{0}^{2}}
		\left[
		2L_{0}+l(\kappa)-\kappa
		+\int_{0}^{\kappa}\frac{[1-l'(t)]^{2}}{1+l'(t)}\,dt
		\right]
		+\frac{1}{12\pi}
		\int_{0}^{\kappa}
		\frac{l'''(t)\,dt}{[1+l'(t)]^{2}[1-l'(t)]}
		\\[4pt]
		&\quad
		+\frac{1}{4\pi}
		\int_{0}^{\kappa}
		\frac{l'(t)[l''(t)]^{2}\,dt}{[1+l'(t)]^{3}[1-l'(t)]^{2}}
		+\frac{l''(0)}{6\pi}
		\int_{-\infty}^{+\infty}
		\frac{g(\mu)\,d\mu}
		{\bigl[1+G(\mu)l'(0)\bigr]^{2}
			\bigl[1-G(\mu)l'(0)\bigr]}
		\\[4pt]
		&\quad
		+\frac{l''(0)}{12\pi}
		\int_{-\infty}^{+\infty}
		\frac{\mu\bigl[1-G(\mu)l'(0)+2\bigl(G(\mu)l'(0)\bigr)^{2}\bigr]}
		{\bigl[1+G(\mu)l'(0)\bigr]^{3}
			\bigl[1-G(\mu)l'(0)\bigr]^{2}}
		\,g'(\mu)\,d\mu
		\\[4pt]
		&\quad
		+\frac{[l'(0)]^{2}l''(0)}{4\pi}
		\int_{-\infty}^{+\infty}
		\frac{\mu G(\mu)\bigl[3-G(\mu)l'(0)+2\bigl(G(\mu)l'(0)\bigr)^{2}\bigr]}
		{\bigl[1+G(\mu)l'(0)\bigr]^{4}
			\bigl[1-G(\mu)l'(0)\bigr]^{3}}
		[g(\mu)]^{2}\,d\mu
		\\[4pt]
		&\quad
		+\frac{[l'(0)]^{2}l''(0)}{2\pi}
		\int_{-\infty}^{+\infty}
		\frac{G^{2}(\mu)g(\mu)\,d\mu}
		{\bigl[1+G(\mu)l'(0)\bigr]^{3}
			\bigl[1-G(\mu)l'(0)\bigr]^{2}}
		\\[6pt]
		&\quad
		+\lim_{\alpha\to0^{+}}\frac{1}{\alpha}\Biggl[
		\frac{l'(0)}{12\pi}
		\int_{-\frac{a}{\alpha}}^{\frac{a}{\alpha}}
		\frac{g'(\mu)\,d\mu}
		{\bigl[1+G(\mu)l'(0)\bigr]^{2}
			\bigl[1-G(\mu)l'(0)\bigr]}
		+\frac{[l'(0)]^{3}}{4\pi}
		\int_{-\frac{a}{\alpha}}^{\frac{a}{\alpha}}
		\frac{G(\mu)[g(\mu)]^{2}\,d\mu}
		{\bigl[1+G(\mu)l'(0)\bigr]^{3}
			\bigl[1-G(\mu)l'(0)\bigr]^{2}}
		\Biggr].
	\end{aligned}
	\label{eq:geral_result}
\end{equation}
The result given by Eq.~\eqref{eq:geral_result} shows explicitly the total energy in the cavity stored from time $t=0$ to $t=\kappa$.
For consistency, it is worth noting that Eq.~\eqref{eq:geral_result} recovers, as expected, the Casimir energy for the static case which occurs when $L(t)=L_0$ and $l'(t)=l''(t)=l'''(t)=0$.
We highlight the presence of terms proportional to $1/\alpha$, which indicate divergences in the energy. 
These divergent terms exist only if the mirror velocity at $t=0$ is non-null
[$l^\prime(0)\neq 0$], or, in other words, if there is a jump in the velocity at $t=0$.
More specifically, these terms proportional to $1/\alpha$ are related to the 
propagation, within the cavity, of terms in the energy density involving Dirac $\delta$ functions.
On the other hand, if the mirror velocity at $t=0$ is zero [$l^\prime(0)= 0$], that is, in other words, there is no jump in the velocity, all terms proportional to $1/\alpha$ disappear, and there is no divergence in the total energy in the cavity. 
Moreover, in the latter case, all terms proportional to $l^\prime(0)$ become null, which reduces Eq.~\eqref{eq:geral_result} to
\begin{equation}
	\begin{split}
		&\lim_{\alpha\to0^{+}}
		\int_{0}^{L_{\alpha}(\kappa)}\mathcal{T}(\kappa,x)\,dx
		= -\frac{\pi}{48L_{0}^{2}}
		\left[
		2L_{0}+l(\kappa)-\kappa
		+\int_{0}^{\kappa}\frac{[1-l'(t)]^{2}}{1+l'(t)}\,dt
		\right]
		+\frac{1}{12\pi}
		\int_{0}^{\kappa}
		\frac{l'''(t)\,dt}{[1+l'(t)]^{2}[1-l'(t)]}
		\\[4pt]
		&\quad
		+\frac{1}{4\pi}
		\int_{0}^{\kappa}
		\frac{l'(t)[l''(t)]^{2}\,dt}
		{[1+l'(t)]^{3}[1-l'(t)]^{2}}
		+\frac{l''(0)}{12\pi}.
	\end{split}
	\label{eq:TE_vel_0}
\end{equation}
As for the case of $l^{\prime\prime}(0)\neq0$ (which means that there is a jump
in the acceleration at $t=0$), then a constant
term ${l''(0)}/{12\pi}$ survives.
This term is related to propagation of a Dirac $\delta$ term in the energy density in the cavity (see Appendix \ref{sec:origem_delta}).
On the other hand, if $l^{\prime\prime}(0)=0$ (which means that there is no jump
also in the acceleration of the mirror), then the
term ${l''(0)}/{12\pi}$ vanishes, and there is no
Dirac $\delta$ term in the energy density.
It is worth noting that the term ${l''(0)}/{12\pi}$, accompanied by a Dirac delta, appears in the expression for energy density in several studies in the literature that have investigated models with discontinuities in acceleration (see Refs. \cite{Fulling-Davies-PRSA-1976,Law-PRL-1994,Ford-Roman-PRD-2004}).
As an application and consistency test of our general result given by Eq.~\eqref{eq:geral_result}, we used the law of motion presented by Law \cite{Law-PRL-1994}:
\begin{equation}
	L(t)=L_0+\frac{L_0}{2\pi}
	\left[
	\arcsin\!\left(
	\sin\theta\,\cos\frac{2\pi t}{L_0}
	\right)-\theta
	\right],
	\label{eq:mov_Law}
\end{equation}
where $\theta=\arctan(\pi\epsilon/L_0)$, $L_0$ is the static length of the cavity and $\epsilon$ is the amplitude of the right mirror's oscillation. 
Comparing the structure of Eq.~\eqref{eq:Heav_mot_limit} with Eq.~\eqref{eq:mov_Law}, we identified that
\begin{equation}
	l(t)=\frac{L_0}{2\pi}
	\left[
	\arcsin\!\left(
	\sin\theta\,\cos\frac{2\pi t}{L_0}
	\right)-\theta
	\right].
	\label{eq:l_Law}
\end{equation}
Substituting Eq.~\eqref{eq:l_Law} into Eq.~\eqref{eq:TE_vel_0}, we find
that the term $l''(0)/12\pi$ results in $-\pi\epsilon/6L_0^2$.
As expected, this reproduces the contribution of the Dirac delta term
to the total energy in the cavity reported in Ref.~\cite{Law-PRL-1994}.
Furthermore, the values we obtain for the total energy in the cavity
using Eq.~\eqref{eq:l_Law} agree with the numerical results obtained
with the Dynamical Casimir Package (see Ref.~\cite{Alves-Granhen-CPC-2014}).

\subsection{Comparing our results with those in the literature for $l'(0)\neq0$}

As already mentioned, in the cases where there is a jump in velocity at $t=0$ [$l'(0)\neq0$], the divergent terms remain in Eq.~\eqref{eq:geral_result}, and the total energy in the cavity diverges.
This result (valid for a general function $L(t)$ and, consequently, for any $|L^\prime (t)|<1$) is compatible with that obtained by Moore \cite{Moore-JMP-1970} assuming that $|L^\prime (t)| \ll 1$. 
Moore obtained that the total number of created particles is divergent if the law of motion presents a discontinuity in the velocity \cite{Moore-JMP-1970}.
In this context, a divergent total particle number in a one-dimensional cavity necessarily implies a divergent total energy, as follows from
\begin{equation}
	\sum_{n=1}^{\infty}N_{n}=\infty\;\Rightarrow\;\sum_{n=1}^{\infty}\frac{n\pi}{L_{\text{fin}}}N_{n}=\infty,
\end{equation}
where $N_{n}$ is the number of particles in the $n$-th mode, and $L_{\text{fin}}$ is the final
length of the cavity.
Our result of the divergence in the total energy in the cavity when $l'(0)\neq0$
is also compatible with those obtained by Fulling--Davies \cite{Fulling-Davies-PRSA-1976} and
Castagnino--Ferraro \cite{Castagnino-Ferraro-AnnPhys-1984}.
Note that, as mentioned by Castagnino--Ferraro \cite{Castagnino-Ferraro-AnnPhys-1984},
this divergence in energy occurs ``due to the non-physical nature of the motion, i.e., its infinite accelerations" \cite{Castagnino-Ferraro-AnnPhys-1984}.

\subsection{Comparing our results with those in the literature for $l'(0)=0$} 

As already mentioned, in the cases where there is no jump in velocity at $t=0$ [$l'(0)=0$], the total energy in the cavity is finite and is given by Eq.~\eqref{eq:TE_vel_0}. 
This result [valid for a general function $L(t)$] is compatible with those obtained by Law \cite{Law-PRL-1994} and Wu \cite{Wu-PRA-1999}, who considered a family of
resonant (oscillatory) laws of motion.
This general result is also compatible with that obtained by Ford and Roman \cite{Ford-Roman-PRD-2004} who investigated particular trajectories in which a mirror, initially at rest, begins to accelerate with a constant acceleration, and acquiring a non-null constant velocity, without jumps in the velocity.

\section{Final Remarks}\label{sec:final_remarks}

As pointed out earlier, several articles have investigated the relation between divergences in the energy density or total energy inside a cavity and discontinuities in the velocity or acceleration of the mirror \cite{Moore-JMP-1970, Fulling-Davies-PRSA-1976,Castagnino-Ferraro-AnnPhys-1984, Law-PRL-1994, Wu-PRA-1999, Ford-Roman-PRD-2004}. These studies have all been limited to non-relativistic motion and perturbative calculations \cite{Moore-JMP-1970}, or to specific laws of motion \cite{Fulling-Davies-PRSA-1976,Castagnino-Ferraro-AnnPhys-1984, Law-PRL-1994, Wu-PRA-1999, Ford-Roman-PRD-2004}.
In this paper, considering a general law of motion (even relativistic), 
we investigated in an exact manner (nonperturbative) the relation between divergences in the total energy and energy density inside a dynamical cavity and discontinuities in the time-derivatives of the law of motion. 
Thus, we generalized earlier discussions in the literature \cite{Moore-JMP-1970, Fulling-Davies-PRSA-1976,Castagnino-Ferraro-AnnPhys-1984, Law-PRL-1994, Wu-PRA-1999, Ford-Roman-PRD-2004}, showing in an exact manner that the following divergences are related to discontinuities in the derivatives of the mirror trajectory, namely: discontinuities in the velocity lead to a divergent total energy, while discontinuities in the acceleration yield finite contributions to the total energy, but containing Dirac $\delta$-terms in the energy density.


\begin{acknowledgments}

The authors thank Edney R. Granhen for useful discussions.
O.J.N.N, M.F.A and S.S.C were partially supported by Coordenação de Aperfeiçoamento de Pessoal de Nível Superior (CAPES) - Brazil, Finance Code 001. 
D.T.A was partially supported by 
Conselho Nacional de Desenvolvimento Científico e Tecnológico
(CNPq) - Brazil, under Grant No. 309521/2026-2.
This work was also partially supported by CNPq - Brazil, under Grant No. 408735/2023-6.
%
%

\end{acknowledgments}


\appendix

\section{Integration $\lim_{\alpha\to0^{+}}\int_{-a}^{+a}h_{0}(\alpha,t)\delta_{\alpha}(t)dt$}\label{App_delta}

Let us investigate the behavior of the integration of a $\delta_{\alpha}(t)$ function in a symmetric interval considering a generic function $h_{0}(\alpha,t)$, i.e.,
\begin{equation}
	\int_{-a}^{+a}h_{0}(\alpha,t)\delta_{\alpha}(t)dt.
	\label{eq:int_h0_delta}
\end{equation}
We propose the change of variable given by $t=\mu\alpha$.
Therefore, using this change of variable and Eq.~\eqref{eq:delta_alpha}, we obtain
\begin{eqnarray}
	\int_{-a}^{+a}h_{0}(\alpha,t)\delta_{\alpha}(t)dt & = & \int_{-a/\alpha}^{+a/\alpha}h(\alpha,\mu)g(\mu)d\mu,
\end{eqnarray}
where $h(\alpha,\mu)\equiv h_0(\alpha,\alpha\mu)$.
Now, expanding $h(\alpha,\mu)$ in a Taylor series for $\alpha=0$ and $\mu=0$, we have
\begin{eqnarray*}
	\int_{-a}^{+a}h_{0}(\alpha,t)\delta_{\alpha}(t)dt & = & \int_{-a/\alpha}^{+a/\alpha}\left[h(0,0)+\left.\frac{\partial h(\alpha,\mu)}{\partial\alpha}\right|_{\alpha,\mu=0}\alpha\right.\\
	&  & \left.+\left.\frac{\partial h(\alpha,\mu)}{\partial\mu}\right|_{\alpha,\mu=0}\mu+\frac{1}{2}\left.\frac{\partial^2 h(\alpha,\mu)}{\partial\alpha^2}\right|_{\alpha,\mu=0}\alpha^{2}\right. \nonumber \\
	&  & \left.+\left.\frac{\partial^2 h(\alpha,\mu)}{\partial\alpha\partial\mu}\right|_{\alpha,\mu=0}\alpha \mu+\frac{1}{2}\left.\frac{\partial^2 h(\alpha,\mu)}{\partial\mu^2}\right|_{\alpha,\mu=0}\mu^{2}\right. \nonumber \\
	&  & \left.+\frac{1}{6}\left.\frac{\partial^3 h(\alpha,\mu)}{\partial\alpha^3}\right|_{\alpha,\mu=0}\alpha^{3}+\frac{1}{2}\left.\frac{\partial^3 h(\alpha,\mu)}{\partial\alpha^2\partial\mu}\right|_{\alpha,\mu=0}\alpha^{2}\mu\right. \nonumber \\
	&  & \left.+\frac{1}{2}\left.\frac{\partial^3 h(\alpha,\mu)}{\partial\alpha\partial\mu^2}\right|_{\alpha,\mu=0}\alpha \mu^{2}+\frac{1}{6}\left.\frac{\partial^3 h(\alpha,\mu)}{\partial\mu^3}\right|_{\alpha,\mu=0}\mu^{3}+...\right]g(\mu)d\mu.
\end{eqnarray*}
Taking the limit $\alpha\to0^{+}$, and using Eq.~\eqref{eq:g(u)}, one can find that
\begin{eqnarray}
	\lim_{\alpha\to0^+}\int_{-a/\alpha}^{+a/\alpha}g(\mu)d\mu&=&1, \label{eq:int-g}\\
	\lim_{\alpha\to0^+}\int_{-a/\alpha}^{+a/\alpha}\mu^{n}g(\mu)d\mu&=&\begin{cases}
		0, & \text{if }n\text{ odd},\\
		\text{constant}, & \text{if }n\text{ even}.\label{eq:int-n-g}
	\end{cases}
\end{eqnarray}
Thus, using the results described by Eqs.~\eqref{eq:int-g} and \eqref{eq:int-n-g}, we conclude that 
\begin{eqnarray*}
	\lim_{\alpha\to0^{+}}\int_{-a}^{+a}h_{0}(\alpha,t)\delta_{\alpha}(t)dt & = & \lim_{\alpha\to0^{+}}h(0,0)\int_{-a/\alpha}^{+a/\alpha}g(\mu)d\mu \\
	& & \mbox{ } + \lim_{\alpha\to0^{+}}\int_{-a/\alpha}^{+a/\alpha}\left[\left.\frac{\partial h(\alpha,\mu)}{\partial\alpha}\right|_{\alpha,\mu=0}\alpha+\left.\frac{\partial h(\alpha,\mu)}{\partial\mu}\right|_{\alpha,\mu=0}\mu\right. \nonumber \\
	& & \left. +\frac{1}{2}\left.\frac{\partial^2 h(\alpha,\mu)}{\partial\alpha^2}\right|_{\alpha,\mu=0}\alpha^{2} +\left.\frac{\partial^2 h(\alpha,\mu)}{\partial\alpha\partial\mu}\right|_{\alpha,\mu=0}\alpha \mu\right. \nonumber \\
	& & \left. +\frac{1}{2}\left.\frac{\partial^2 h(\alpha,\mu)}{\partial\mu^2}\right|_{\alpha,\mu=0}\mu^{2}+\frac{1}{6}\left.\frac{\partial^3 h(\alpha,\mu)}{\partial\alpha^3}\right|_{\alpha,\mu=0}\alpha^{3}\right. \nonumber \\
	& & \left. +\frac{1}{2}\left.\frac{\partial^3 h(\alpha,\mu)}{\partial\alpha^2\partial\mu}\right|_{\alpha,\mu=0}\alpha^{2}\mu+\frac{1}{2}\left.\frac{\partial^3 h(\alpha,\mu)}{\partial\alpha\partial\mu^2}\right|_{\alpha,\mu=0}\alpha \mu^{2}\right. \nonumber \\
	& & \left. +\frac{1}{6}\left.\frac{\partial^3 h(\alpha,\mu)}{\partial\mu^3}\right|_{\alpha,\mu=0}\mu^{3}+...\right]g(\mu)d\mu. \nonumber
\end{eqnarray*}
We note that the term with $\mu$ vanishes because $g(\mu)$ is even and the terms with a global $\alpha$ vanish in the limit.
In this sense, we have
\begin{equation}
	\lim_{\alpha\to0^{+}}\int_{-a}^{+a}h_{0}(\alpha,t)\delta_{\alpha}(t)dt= \int_{-\infty}^{+\infty}h(0,\mu)g(\mu)d\mu.
	\label{eq:int_h0_delta_final}
\end{equation}


\section{Integration $\lim_{\alpha\to0^{+}}\int_{-a}^{+a}h_{0}(\alpha,t)\delta'_{\alpha}(t)dt$}\label{App_delta_linha}

Similar to the discussion in Appendix \ref{App_delta}, let us investigate the behavior of the integration of a $\delta'_{\alpha}(t)$ function in a symmetric interval considering a generic function $h_{0}(\alpha,t)$, i.e., 
\begin{equation}
	\int_{-a}^{+a}h_{0}(\alpha,t)\delta'_{\alpha}(t)dt.
	\label{eq:int_h0_delta_prime}
\end{equation}
Using the variable change $t=\mu\alpha$ and Eq.~\eqref{eq:delta_alpha}, we find
\begin{equation}
	\int_{-a}^{+a}h_{0}(\alpha,t)\delta'_{\alpha}(t)dt=\frac{1}{\alpha}\int_{-a/\alpha}^{+a/\alpha}h(\alpha,\mu)g'(\mu)d\mu. \label{eq:qualquer-4}
\end{equation}
Expanding the $h$ function in a Taylor series for $\alpha=0$ and $\mu=0$, we have
\begin{eqnarray*}
	\int_{-a}^{+a}h_{0}(\alpha,t)\delta'_{\alpha}(t)\,dt
	&=& \frac{1}{\alpha}\int_{-a/\alpha}^{+a/\alpha}h(0,\mu)g'(\mu)\,d\mu
	+\int_{-a/\alpha}^{+a/\alpha}
	\left.\frac{\partial h(\alpha,\mu)}{\partial\alpha}\right|_{\alpha=0}
	g'(\mu)\,d\mu\\
	&&+\int_{-a/\alpha}^{+a/\alpha}\left[
	\frac{1}{2}\left.\frac{\partial^2 h(\alpha,\mu)}{\partial\alpha^2}\right|_{\alpha,\mu=0}\alpha
	+\frac{1}{6}\left.\frac{\partial^3 h(\alpha,\mu)}{\partial\alpha^3}\right|_{\alpha,\mu=0}\alpha^2
	\right.\\
	&&\left.+\frac{1}{2}\left.\frac{\partial^3 h(\alpha,\mu)}{\partial\alpha^2\partial\mu}\right|_{\alpha,\mu=0}
	\alpha\mu+\cdots\right]g'(\mu)\,d\mu.
\end{eqnarray*}
Taking the limit $\alpha\to0^{+}$, one finds
\begin{equation}
	\lim_{\alpha\to0^{+}}\int_{-a}^{+a}h_{0}(\alpha,t)\delta'_{\alpha}(t)dt=\lim_{\alpha\to0^{+}}\frac{1}{\alpha}\int_{-a/\alpha}^{+a/\alpha}h(0,\mu)g'(\mu)d\mu+\int_{-\infty}^{+\infty}\left.\frac{\partial h(\alpha,\mu)}{\partial\alpha}\right|_{\alpha=0}g'(\mu)d\mu.
	\label{eq:int_h0_delta_prime_final}
\end{equation}
%

\section{Integration $\lim_{\alpha\to0^{+}}\int_{-a}^{+a}h_{0}(\alpha,t)\left[\delta_{\alpha}(t)\right]^{2}dt$}\label{App_delta_quad}

Similar to the discussion in Appendices \ref{App_delta} and \ref{App_delta_linha}, let us investigate the behavior of the $\left[\delta_{\alpha}(t)\right]^{2}$ integration in a symmetric interval considering a generic function $h_{0}(\alpha,t)$, i.e.,
\begin{equation}
	\int_{-a}^{+a}h_{0}(\alpha,t)\left[\delta_{\alpha}(t)\right]^{2}dt.
	\label{eq:int_h0_delta2}
\end{equation}
Using the variable change $t=\mu\alpha$ and Eq.~\eqref{eq:delta_alpha} again, we obtain
\begin{eqnarray*}
	\int_{-a}^{+a}h_{0}(\alpha,t)\left[\delta_{\alpha}(t)\right]^{2}dt & = & \frac{1}{\alpha}\int_{-a/\alpha}^{+a/\alpha}h(\alpha,\mu)\left[g(\mu)\right]^{2}d\mu.
\end{eqnarray*}
Here, the factor $1/\alpha$ accompanying the integration is the same as in Appendix \ref{App_delta_linha} [see Eq.~\eqref{eq:qualquer-4}], so expanding the $h$ function in a Taylor series for $\alpha=0$ and $\mu=0$ and after that, taking the limit $\alpha\to 0^{+}$, we obtain
\begin{equation}
	\lim_{\alpha\to0^{+}}\int_{-a}^{+a}h_{0}(\alpha,t)\left[\delta_{\alpha}(t)\right]^{2}dt = \lim_{\alpha\to0^{+}}\frac{1}{\alpha}\int_{-a/\alpha}^{+a/\alpha}h(0,\mu)\left[g(\mu)\right]^{2}d\mu+\int_{-\infty}^{+\infty}\left.\frac{\partial h(\alpha,\mu)}{\partial\alpha}\right|_{\alpha=0}\left[g(\mu)\right]^{2}d\mu.
	\label{eq:int_h0_delta2_final}
\end{equation}


\section{Origin of the Dirac delta contribution for the total energy inside the cavity}\label{sec:origem_delta}

In the case where $l'(0)=0$ and $l''(0)\neq0$, Eq.~\eqref{eq:result_B_I} results in
\begin{equation}
	\begin{aligned}
		\lim_{\alpha\to0^{+}}
		\int_{0}^{L_{\alpha}(\kappa)}
		\mathcal{B}_{\mathrm I}\bigl(t_1(\kappa+x)\bigr)\,dx
		&= -\frac{1}{12\pi}
		\int_{0}^{\kappa}
		\frac{l'''(t)\,dt}{[1+l'(t)]^{2}[1-l'(t)]}
		\\
		&\quad -\frac{l''(0)}{12\pi}
		\int_{-\infty}^{+\infty}\mu g'(\mu)\,d\mu
		-\frac{l''(0)}{6\pi}
		\int_{-\infty}^{+\infty}g(\mu)\,d\mu .
	\end{aligned}
	\label{eq:B_I_vel_zero}
\end{equation}
Using Eq.~\eqref{eq:g(u)}, the integrals result in $\int_{-\infty}^{+\infty}\mu g'(\mu)\,d\mu=-\int_{-\infty}^{+\infty}g(\mu)\,d\mu=-1$ and we have
\begin{equation}
\lim_{\alpha\to0^{+}}
\int_{0}^{L_{\alpha}(\kappa)}
\mathcal{B}_{\mathrm I}\bigl(t_1(\kappa+x)\bigr)\,dx= -\frac{1}{12\pi}
\int_{0}^{\kappa}
\frac{l'''(t)\,dt}{[1+l'(t)]^{2}[1-l'(t)]}-\frac{l''(0)}{12\pi}.
\end{equation}
In this way, the term proportional to the initial acceleration $l''(0)$ comes entirely from $\mathcal{B}_{\mathrm I}$, which contains the third derivative of the mirror trajectory [Eq.~\eqref{eq:B_I}].
To identify the origin of this term, we differentiate the velocity $L'_\alpha(t)=\theta_\alpha(t)l'(t)$ twice and obtain
\begin{equation}
	L'''_\alpha(t)
	=l'(t)\delta'_\alpha(t)
	+2l''(t)\delta_\alpha(t)
	+\theta_\alpha(t)l'''(t).
	\label{eq:limit_L_3}
\end{equation}
Taking the limit $\alpha\to0^+$ in Eq.~\eqref{eq:limit_L_3} we can use the identity \cite{Kanwal-2004}
%
%
\begin{equation}
f(x)\delta^{(n)}(x-x_{0})=(-1)^{n}\sum_{k=0}^{n}\frac{(-1)^{k}n!}{k!(n-k)!}f^{(n-k)}(x_{0})\delta^{(k)}(x-x_{0}),
\end{equation}
and, as a result, obtain
\begin{align}
	l'(t)\delta'(t)
	&=l'(0)\delta'(t)-l''(0)\delta(t),\\
	l''(t)\delta(t)
	&=l''(0)\delta(t).
\end{align}
Since $l'(0)=0$, the first term in Eq.~\eqref{eq:limit_L_3} contributes $-l''(0)\delta(t)$, while the second contributes $2l''(0)\delta(t)$. 
Their sum at the limit $\alpha\to 0^{+}$ gives
\begin{equation}
	\lim_{\alpha\to0^{+}}L'''_\alpha(t)=
	l''(0)\delta(t)+\theta(t)l'''(t).
	\label{eq:delta_origem}
\end{equation}
The coefficient $l''(0)$ is the jump in the mirror acceleration
at $t=0$. 
The two integrals over $\mu$ in Eq.~\eqref{eq:B_I_vel_zero} thus give the integrated contribution
of a single Dirac delta pulse. 
Since $\mathcal B$ enters the energy density with a minus sign, the contribution of this pulse to the total energy in the cavity is $+l''(0)/(12\pi)$.

\clearpage

%

\end{document}